\documentclass[a4paper,11pt]{LTJournalArticle}
\usepackage{amsmath,amsfonts}
\usepackage{tikz}
\usepackage{csquotes}
\usepackage{pgfplots}
\usepackage{comment}
\usepackage{amsthm}
\theoremstyle{plain}
\newtheorem*{theorem}{Theorem}
\newtheorem*{proposition}{Proposition}
\theoremstyle{definition}
\newtheorem*{definition}{Definition}
\usepgfplotslibrary{groupplots}
\pgfplotsset{compat=1.18}
\usepackage[backend=biber,style=authoryear,giveninits=false,uniquename=false,maxcitenames=2,maxbibnames=99,dashed=false]{biblatex}
\renewbibmacro{in:}{%
  \ifentrytype{article}
    {}
    {\printtext{\bibstring{in}\intitlepunct}}}
\AtEveryBibitem{%
  \ifentrytype{article}
    {\clearfield{number}\clearfield{issue}}
    {}}    
\runninghead{}
\footertext{}

\title{\LARGE Correction to: Recursive Preferences, Correlation Aversion, \\[0.35em]
and the Temporal Resolution of Uncertainty
       }
\author{%
    \orcidlink{0000-0002-3508-0237} Thomas Meissner\textsuperscript{1}
    \qquad
    \orcidlink{0009-0002-3371-2242} Maximilian L. Schmitt\textsuperscript{1,2}
     \qquad
    \orcidlink{0000-0002-1220-0291} Lorenzo Stanca\textsuperscript{3}
    }
\date{\footnotesize
    \textsuperscript{1}Department of Microeconomics and Public Economics, Maastricht University\\
    \textsuperscript{2}Independent Max Planck Research Group “Behavioral Economics of Crime and Conflict”,\\
    Max Planck Institute for the Study of Crime, Security and Law\\
    \textsuperscript{3} ESOMAS Department and Collegio Carlo Alberto, University of Turin\\
}

\renewcommand{\maketitlehookd}{%
    \begin{abstract}
        \noindent
        \textcite{stanca2026} argues that recursive preferences imply correlation aversion when they exhibit a uniform preference for early resolution of uncertainty and their risk adjustment has nondecreasing relative risk aversion. We provide a counterexample using Epstein--Zin preferences and lotteries with three possible consumption levels. Starting from an i.i.d.\ lottery, we apply two correlation-increasing transformations that preserve the marginal distribution of consumption in each period. The first lowers utility but the second raises it, which violates correlation aversion. The same lotteries also show that more correlation need not mean more information in the Blackwell sense, contrary to Stanca's Proposition~3. Lorenzo Stanca regrets these errors. We identify where the proofs do not go through and restore both results by revising the definition of correlation-increasing transformations so that they act on all pairs of consumption levels at once; with two consumption levels, the revised and original transformations coincide. We also show that the uniform preference for early resolution can be weakened to decreasing absolute risk aversion.
    \end{abstract}%
}

\hypersetup{
    pdftitle={Corrigendum to “Recursive Preferences, Correlation Aversion, and the Temporal Resolution of Uncertainty”},
    pdfauthor={Thomas Meissner, Maximilian L. Schmitt and Lorenzo Stanca}
}
\newcommand{\lotterytree}[3]{%
  \begin{scope}[xshift=#1]
    \node at (0,.55) {$#2$};
    \node (root) at (0,0) {$9$};
    \foreach \position/\outcome in {-3/9,0/16,3/144}{%
      \node (first\outcome) at (\position,-1.6) {$\outcome$};
      \draw (root) -- node[pos=.52,fill=white,inner sep=0.65pt]
        {$\tfrac13$} (first\outcome);
    }
    \foreach \parent/\position/\outcome/\probability in {#3}{%
      \node (second\parent-\outcome) at (\position,-3.2) {$\outcome$};
      \draw (first\parent) -- node[pos=.66,fill=white,inner sep=0.65pt]
        {$\probability$} (second\parent-\outcome);
    }
  \end{scope}%
}

\begin{document}
\maketitle

\section{Introduction}\label{sec:intro}

When risk aversion and the elasticity of intertemporal substitution are separated in
the recursive model of \textcite{epsteinZin1989}, agents have a preference over the
temporal resolution of consumption uncertainty \parencite{krepsPorteus1978}. 
\textcite{stanca2026} studies how this preference for early resolution relates to aversion to persistent consumption risks, also named correlation aversion. He argues that when recursive preferences exhibit a uniform preference for early resolution of consumption uncertainty and nondecreasing relative risk aversion, they also imply correlation aversion. We illustrate with a counterexample that this relation does not hold generally. The same lotteries also show that more correlation need not make a lottery more informative in the Blackwell sense, contrary to \textcite[Proposition~3]{stanca2026}. We then identify the steps in the proofs of \textcite[Theorem~1]{stanca2026} and Proposition~3 that do not go through and explain them in the context of our example. Finally, we restore both results by revising the definition of correlation-increasing transformations so that they act on all pairs of consumption levels at once; with two consumption levels, the revised and original transformations coincide. We also show that the uniform preference for early resolution can be weakened to decreasing absolute risk aversion, and we make several minor additional corrections to the original article in Section~\ref{sec:other} and Appendix~B.

\section{Setup and original results}\label{sec:setup}
 
We restate the definitions and results we need in the notation of \textcite{stanca2026}; numbered definitions and results refer to that article. As in its Section~3, we take $T=2$.

Consumption $c_0$ at $t=0$ is deterministic, and consumption $c_1$ and $c_2$ at $t=1,2$ is random. The consumption set is $C=[0,\infty)$ or $C=(0,\infty)$. We only need lotteries $d=(c_0,m)$ in which the distribution of $c_2$ depends on $c_1$ only. Such a lottery is described by the distribution $m_1$ of $c_1$ and the conditional distributions $m_2(\cdot\mid c_1)$ of $c_2$, all with finite support. This is the class $D^*_{0,s}$ of the original article. Let $\Delta_s(C)$ denote the distributions on $C$ with finite support. For $\ell\in\Delta_s(C)$, the \emph{i.i.d.\ lottery} $d^{\mathrm{iid}}(\ell)$ has $m_1=\ell$ and $m_2(\cdot\mid c)=\ell$ for every $c\in C$. The \emph{perfectly correlated lottery} $d^{\mathrm{corr}}(\ell)$ has $m_1=\ell$ and $m_2(c\mid c)=1$ for every $c\in\operatorname{supp}\ell$.
  
\begin{definition}[KP preferences; Definition~1]
Preferences $\succeq\,=(\succeq_t)_{t=0}^{2}$ admit a Kreps--Porteus (KP) recursive
representation $(\varphi,u,\beta)$ if each $\succeq_t$ is represented by $V_t$, where
\begin{equation}
    V_2(c)=u(c),\qquad
    V_t(c,m)=u(c)+\beta\,\varphi^{-1}\!\bigl(\mathbb{E}_m\varphi(V_{t+1})\bigr),
    \quad t=0,1.
    \label{eq:recursion}
\end{equation}
Here $u\colon C\to\mathbb{R}$ is continuous and strictly increasing with
$u(C)=[0,\infty)$ or $u(C)=(0,\infty)$, the discount factor is $\beta\in(0,1]$, and the risk adjustment $\varphi\colon u(C)\to\mathbb{R}$ is continuous and strictly increasing.
The \emph{risk-adjusted continuation utility} is
$\tilde V_t(c,m):=\mathbb{E}_m\varphi(V_{t+1})$ for $t=0,1$.
\end{definition}
 
The original proofs work with $\tilde V_0$. Because $\varphi$ is strictly increasing, $\tilde V_0$ ranks lotteries with the same $c_0$ exactly as $V_0$ does. Epstein--Zin (EZ)
preferences are one example of KP preferences:
\begin{equation}
    u(c)=\frac{c^\rho}{\rho},\qquad
    \varphi(x)=\frac{1}{\alpha}(\rho x)^{\alpha/\rho},
    \qquad 0\neq\alpha<1,\ \rho\in(0,1),\ \alpha\le\rho .
    \label{eq:EZ}
\end{equation}
 
Throughout, differentiability assumptions on risk adjustments
refer to the interior of their domains. For $\varphi\in C^2$
with $\varphi'>0$ on $\operatorname{int}u(C)$, the indices
of absolute and relative risk aversion are
$A_\varphi(x)=-\varphi''(x)/\varphi'(x)$ and
$R_\varphi(x)=xA_\varphi(x)$, respectively, for every
$x\in\operatorname{int}u(C)$. The risk adjustment $\varphi$ has \emph{decreasing absolute risk aversion} (DARA) if $A_\varphi$ is nonincreasing.
 
\begin{definition}[IRRA]
The risk adjustment $\varphi\in C^2$ has \emph{increasing relative risk aversion} (IRRA) if $R_\varphi$ is nondecreasing.
\end{definition}
 
Informally, a preference relation exhibits a \emph{preference for early resolution of uncertainty} (PERU) if it weakly prefers future consumption risk to be resolved at $t=1$ rather than at $t=2$. This is characterized by \textcite[Proposition 1]{stanca2026}.
\begin{proposition}[Proposition~1]
Let preferences admit a KP representation $(\varphi,u,\beta)$ with $\varphi\in C^2$ and $\varphi'>0$ on $\operatorname{int}u(C)$. They
exhibit PERU if and only if
\begin{equation}
    -\beta\,\frac{\varphi''(\beta x+y)}{\varphi'(\beta x+y)}\;\le\;-\frac{\varphi''(x)}{\varphi'(x)}
    \qquad\text{for every } x,y\in\operatorname{int}u(C).
    \label{eq:PERU}
\end{equation}
\end{proposition}
 
In terms of absolute risk aversion, \eqref{eq:PERU} reads
$\beta A_\varphi(\beta x+y)\le A_\varphi(x)$.
 
\begin{definition}[UPI; Definition~4]
The risk adjustment $\varphi$ satisfies a \emph{uniform preference for information}
(UPI) if every preference relation with a KP representation $(\varphi,u,\beta)$ exhibits PERU.
\end{definition}
 
Thus, UPI requires PERU for every admissible $u$ and $\beta$.
For $\varphi\in C^2$ with $\varphi'>0$ on $(0,\infty)$,
Proposition~1 makes this equivalent to \eqref{eq:PERU} holding
for all $x,y>0$ and every $\beta\in(0,1]$, since
$\operatorname{int}u(C)=(0,\infty)$ for every admissible $u$.

\begin{definition}[IECIT; Definition~5]
Consider $d=(c_0,m),\,d'=(c_0,m')\in D^*_{0,s}$. Say that $d$ differs from $d'$ by an
\emph{intertemporal elementary correlation increasing transformation} (IECIT) if and
only if $m_1=m_1'$ and there exist $\varepsilon\ge0$ and a pair $(c,c')$ such that
$c\neq c'$, $m_1(c),m_1(c')\neq0$ and
\begin{align*}
    m_2(c\mid c)   &= m_2'(c\mid c)+\frac{\varepsilon}{m_1'(c)},\\
    m_2(c'\mid c)  &= m_2'(c'\mid c)-\frac{\varepsilon}{m_1'(c)},\\
    m_2(c'\mid c') &= m_2'(c'\mid c')+\frac{\varepsilon}{m_1'(c')},\\
    m_2(c\mid c')  &= m_2'(c\mid c')-\frac{\varepsilon}{m_1'(c')},
\end{align*}
and $m_2=m_2'$ otherwise.
\end{definition}
 
Because $m_1=m_1'$, an IECIT equivalently raises the joint probabilities of the consumption paths
$(c,c)$ and $(c',c')$ by $\varepsilon$ and lowers those of $(c,c')$ and $(c',c)$ by $\varepsilon$. Both marginals are unchanged.
 
\begin{definition}[Correlation order; Definition~6] Given $d,d'\in D^*_{0,s}$, say that $d$ is \emph{more correlated} than $d'$, denoted $d\ge_C d'$, if $d$ differs from $d'$ by a finite number of IECITs.
\end{definition}

Correlation also affects how informative a lottery is. For $d=(c_0,m)\in D^*_{0,s}$, let $M[d]$ be the stochastic matrix whose rows are the distinct conditional distributions $m_2(\cdot\mid c_1)$, $c_1\in\operatorname{supp}m_1$, and let $\mu[d]$ be the row vector of their probabilities under $m_1$. When two such matrices are compared, their columns refer to the same consumption levels.

\begin{definition}[Temporal Blackwell order; Definition~2]
Given $d=(c_0,m),\,d'=(c_0,m')\in D^*_{0,s}$, say that $d$ is \emph{more informative} than $d'$, denoted $d\ge_B d'$, if $m_1=m_1'$ and there exists a stochastic matrix $G$ such that
\[
    M[d']=G\,M[d]
    \qquad\text{and}\qquad
    \mu[d']\,G=\mu[d].
\]
\end{definition}

That is, each conditional distribution of $d'$ is a convex combination of conditional distributions of $d$, so period-1 consumption under $d$ reveals more about period-2 consumption than under $d'$. Intuitively, adding correlation should make period-1 consumption a better predictor of period-2 consumption, and hence make a lottery more informative. Proposition~3 states this for lotteries that are more correlated than an i.i.d.\ lottery.

\begin{proposition}[Proposition~3]
For every $\ell\in\Delta_s(C)$ and $d,d'\in D^*_{0,s}$,
\[
    d\ge_C d'\ge_C d^{\mathrm{iid}}(\ell)
    \quad\Longrightarrow\quad
    d\ge_B d'\ge_B d^{\mathrm{iid}}(\ell).
\]
\end{proposition}

A decision maker may nevertheless dislike additional correlation, which motivates the following definition.
 
\begin{definition}[Correlation aversion; Definition~7] Preferences $\succeq$ exhibit \emph{correlation aversion} if for every $d,d'\in D^*_{0,s}$ and $\ell\in\Delta_s(C)$
\[
    d\ge_C d'\ge_C d^{\mathrm{iid}}(\ell)
    \quad\Longrightarrow\quad
    d^{\mathrm{iid}}(\ell)\succeq_0 d'\succeq_0 d.
\]
\end{definition}
 
In words, starting from an i.i.d.\ lottery, each further step that adds correlation must make the decision maker weakly worse off.

Proposition~3 and Definition~7 together describe a trade-off. More correlation makes period-1 consumption more informative about period-2 consumption, which a decision maker with a preference for early resolution values. But it also makes good and bad outcomes in the two periods coincide: a low outcome today is more likely to be followed by another low outcome rather than offset by a high one, so intertemporal hedging is reduced. Theorem~1 characterizes when this loss of hedging dominates, so that the decision maker is correlation averse.
  
\begin{theorem}[Theorem~1]
Consider $\varphi\in C^3$ that satisfies UPI. Then every preference relation $\succeq$ with KP
representation $(\varphi,u,\beta)$ exhibits correlation aversion if and only if $\varphi$
is concave and satisfies IRRA.
\end{theorem}
 
Since EZ preferences have constant relative risk aversion, Theorem~1 would imply that they exhibit correlation aversion whenever they satisfy UPI. In Section~\ref{sec:counterexample}, we present an EZ preference that satisfies all hypotheses of Theorem~1 but violates correlation aversion, and show that the same lotteries also violate Proposition~3.

\section{Counterexample}\label{sec:counterexample}

\subsection{The lotteries}\label{sec:ce-lotteries}

\begin{figure}[!ht]
    \centering
    \begin{tikzpicture}[x=.56cm,y=1cm,font=\small]
      \node[anchor=east] at (-5,0) {$t=0$};
      \node[anchor=east] at (-5,-1.6) {$t=1$};
      \node[anchor=east] at (-5,-3.2) {$t=2$};
      \lotterytree{0cm}{d^{\mathrm{iid}}(\ell)}{
        9/-4/9/\tfrac13,9/-3/16/\tfrac13,9/-2/144/\tfrac13,
        16/-1/9/\tfrac13,16/0/16/\tfrac13,16/1/144/\tfrac13,
        144/2/9/\tfrac13,144/3/16/\tfrac13,144/4/144/\tfrac13}
      \lotterytree{5.2cm}{d'}{
        9/-3.5/9/\tfrac23,9/-2.5/16/\tfrac13,
        16/-1/9/\tfrac13,16/0/16/\tfrac13,16/1/144/\tfrac13,
        144/2.5/16/\tfrac13,144/3.5/144/\tfrac23}
      \lotterytree{10.4cm}{d}{
        9/-3/9/1,16/-.5/16/\tfrac23,16/.5/144/\tfrac13,
        144/2.5/16/\tfrac13,144/3.5/144/\tfrac23}
    \end{tikzpicture}
    \caption{The three lotteries. Nodes show consumption, and branches show
    conditional probabilities. }
    \label{fig:lotteries}
\end{figure}
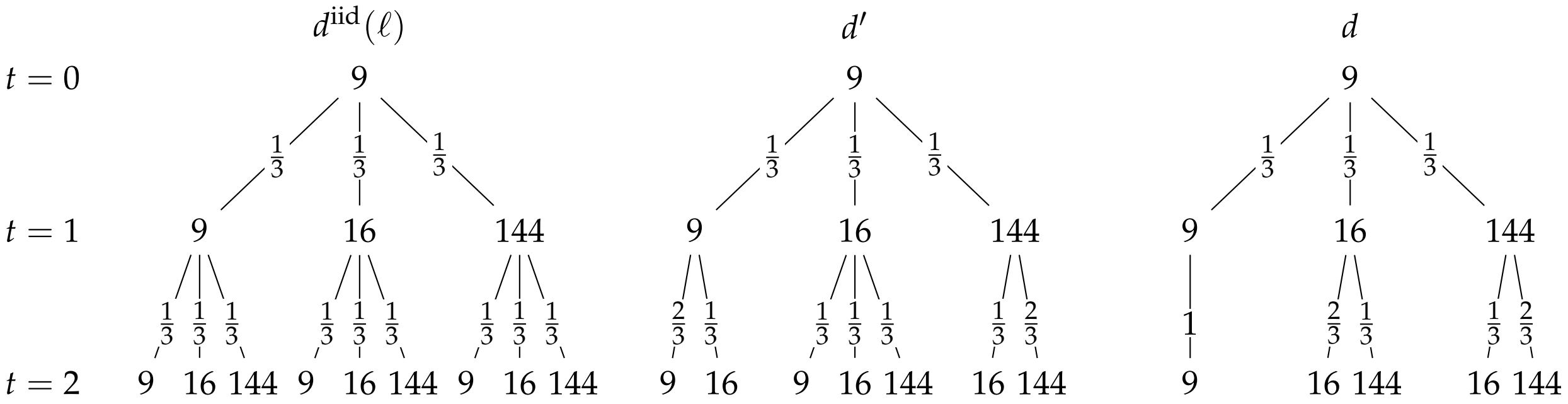

Consider the three lotteries in Figure~\ref{fig:lotteries}. In each lottery, $c_0=9$,
and consumption in periods 1 and 2 is $9$, $16$, or $144$ with equal probability.
Let $\ell$ denote this marginal distribution. In $d^{\mathrm{iid}}(\ell)$ the two draws
are independent. In $d'=(9,m')$ and $d=(9,m)$, the branches out of a period-1 node $c$
give the conditional probabilities $m'_2(\cdot\mid c)$ and $m_2(\cdot\mid c)$ for period~2.

We apply two IECITs \parencite[Definition~5]{stanca2026}, each with $\varepsilon=1/9$. In each step, the
lottery before the step plays the role of $d'$ in \textcite[Definition~5]{stanca2026} and the lottery after
it the role of $d$. Starting from $d^{\mathrm{iid}}(\ell)$, we use the pair
$(c,c')=(9,144)$ to obtain $d'$. We then use $(c,c')=(9,16)$ to go from $d'$ to $d$.
The first-period distribution is $\ell$ throughout, so $m_1'(c)=m_1'(c')=1/3$, and
$\varepsilon/m_1'(\cdot)=1/3$. Each step therefore raises the conditional probability
of $c$ after $c$, and of $c'$ after $c'$, by $1/3$. It lowers the conditional
probability of $c'$ after $c$, and of $c$ after $c'$, by $1/3$, and leaves all other
conditional probabilities unchanged. After a first
$9$, for example, the chance of another $9$ rises from $1/3$ to $2/3$ to~$1$. Both
marginals remain $\ell$. By \textcite[Definition~6]{stanca2026},
\[
    d\ge_C d'\ge_C d^{\mathrm{iid}}(\ell).
\]

\begin{samepage}
\subsection{Theorem~1}\label{sec:ce-theorem1}

We use the recursion \eqref{eq:recursion}, where $\mathbb{E}_m$ averages over the
branches out of the current node. For $(\alpha,\rho,\beta)=(-\tfrac12,\tfrac12,\tfrac12)$,
which satisfies the parameter restrictions in \eqref{eq:EZ}, the Epstein--Zin
specification gives
\[
    u(c)=\frac{c^\rho}{\rho}=2\sqrt{c},\qquad
    \varphi(x)=\frac{1}{\alpha}(\rho x)^{\alpha/\rho}=-\frac{4}{x}.
\]
\end{samepage}

We take $C=(0,\infty)$,
because $\varphi$ is not defined at $0$. Then $u$ is continuous and strictly increasing
with $u(C)=(0,\infty)$, as \textcite[Definition~1]{stanca2026} requires. The hypotheses of \textcite[Theorem~1]{stanca2026} hold:
\begin{itemize}
    \item $\varphi\in C^3$: $\varphi$ is smooth on $(0,\infty)$, with
          $\varphi'(x)=4/x^2$ and $\varphi''(x)=-8/x^3$.
    \item UPI: since $-\varphi''(x)/\varphi'(x)=2/x$, condition \eqref{eq:PERU} reads
          $2\beta/(\beta x+y)\le 2/x$, which holds for all $x,y>0$ and every
          $\beta\in(0,1]$. Hence every preference relation with a KP representation
          $(\varphi,u,\beta)$ exhibits PERU.
    \item $\varphi$ is concave, since $\varphi''(x)<0$.
    \item IRRA: $R_\varphi(x)=x\cdot (2/x)=2$ is constant, hence nondecreasing.
\end{itemize}

Using the probabilities in Figure~\ref{fig:lotteries}, we get
\[
    \begin{aligned}
        V_0\bigl(d^{\mathrm{iid}}(\ell)\bigr)&=\frac{55101}{4196}\approx13.132,\\
        V_0(d')&=\frac{186924}{14579}\approx12.821,\\
        V_0(d)&=\frac{15153}{1180}\approx12.842.
    \end{aligned}
\]
Given this correlation order, Theorem~1 would imply $d'\succeq_0 d$.
The values give $V_0(d)>V_0(d')$, so $d\succ_0 d'$.

\subsection{Proposition~3}\label{sec:ce-prop3}

The same lotteries show that more correlation need not mean more information. Since $d\ge_C d'\ge_C d^{\mathrm{iid}}(\ell)$, Proposition~3 would imply $d\ge_B d'$. Listing the conditional distributions in Figure~\ref{fig:lotteries} for $c_1=9,16,144$, with columns $9,16,144$,
\[
    M[d']=\begin{bmatrix}
        \tfrac23 & \tfrac13 & 0\\[2pt]
        \tfrac13 & \tfrac13 & \tfrac13\\[2pt]
        0 & \tfrac13 & \tfrac23
    \end{bmatrix},
    \qquad
    M[d]=\begin{bmatrix}
        1 & 0 & 0\\[2pt]
        0 & \tfrac23 & \tfrac13\\[2pt]
        0 & \tfrac13 & \tfrac23
    \end{bmatrix},
\]
and $\mu[d']=\mu[d]=(\tfrac13,\tfrac13,\tfrac13)$. Suppose a stochastic matrix $G$ satisfied $M[d']=G\,M[d]$. Its first row $(g_1,g_2,g_3)$ would satisfy
\[
    \bigl(\tfrac23,\tfrac13,0\bigr)
    =g_1\,(1,0,0)+g_2\,\bigl(0,\tfrac23,\tfrac13\bigr)+g_3\,\bigl(0,\tfrac13,\tfrac23\bigr).
\]
The first entry gives $g_1=\tfrac23$ and the last entry gives $g_2=g_3=0$, so $g_1+g_2+g_3\neq1$. Hence $d\not\ge_B d'$. Intuitively, after a first $9$, the lottery $d'$ rules out $144$ in period~2 but leaves $9$ and $16$ possible, whereas every convex combination of conditional distributions of $d$ that rules out $144$ also rules out $16$. The reverse ranking fails too, because $(1,0,0)$ is not a convex combination of the rows of $M[d']$, each of which puts probability $\tfrac13$ on $16$. Thus $d$ and $d'$ are not ranked by $\ge_B$, although both are more informative than $d^{\mathrm{iid}}(\ell)$ (take $G=\mu[d]$ and $G=\mu[d']$, respectively).

Taken together, we have shown the following.

\begin{proposition}
There exist preferences with a KP representation $(\varphi,u,\beta)$, where $\varphi\in C^3$ is concave and satisfies UPI and IRRA, that do not exhibit correlation aversion. Moreover, there exist $\ell\in\Delta_s(C)$ and $d,d'\in D^*_{0,s}$ such that $d\ge_C d'\ge_C d^{\mathrm{iid}}(\ell)$ but $d\not\ge_B d'$.
\end{proposition}

\section{Where the proofs do not go through}\label{sec:proofs}

Both arguments reduce a chain of correlation-increasing transformations to its individual steps. The proof of Proposition~3 considers only steps that act on the same pair of consumption levels. The proof of Theorem~1 allows different pairs, but joins the steps in a way that does not preserve the smoothness on which it relies.

\subsection{Theorem~1}\label{sec:proof-theorem1}
 
The proof of sufficiency \parencite[Appendix~A.9]{stanca2026} follows
$\tilde V_0$ along a chain of IECITs from $d^{\mathrm{iid}}(\ell)$ to
$d^{\mathrm{corr}}(\ell)$. For the $k$-th of $N$ IECITs, let $U_k(s)$, $s\in[0,1]$, be
$\tilde V_0$ once the fraction $s$ of the transformation has been carried out. By
Lemma~A.3, each $U_k$ is twice continuously differentiable and convex. The proof
concatenates these functions into
\[
    U(x)=U_k\bigl(Nx-(k-1)\bigr)\qquad\text{for } x\in\bigl[\tfrac{k-1}{N},\tfrac{k}{N}\bigr],
    \quad k=1,\dots,N,
\]
so that $U(0)=\tilde V_0\bigl(d^{\mathrm{iid}}(\ell)\bigr)$ and
$U(1)=\tilde V_0\bigl(d^{\mathrm{corr}}(\ell)\bigr)$. It then argues in three steps.
\begin{enumerate}
    \item[(i)] IRRA implies $\lim_{\varepsilon\to1}U'(\varepsilon)\le0$.
    \item[(ii)] By Lemma~2 of \textcite{LeobacherSteinicke2022}, $U$ is Lipschitz.
          ``Applying the same reasoning to $U'$'', $U'$ is treated as
          Lipschitz as well, and ``[s]ince $U$ and $U'$ are Lipschitz continuous, they
          are also absolutely continuous''.
    \item[(iii)] Hence
          $\lim_{\varepsilon\to1}U'(\varepsilon)-U'(\tilde\varepsilon)
          =\int_{\tilde\varepsilon}^{1}U''(t)\,dt\ge0$, so $U'\le0$ on $(0,1)$ and $U$
          is nonincreasing along the chain.
\end{enumerate}
 
Step~(ii) does not go through in general. Lemma~2 of \textcite{LeobacherSteinicke2022} states that a function
on an interval that is continuous and piecewise Lipschitz is Lipschitz.\footnote{\textcite{stanca2026}
cites this result as ``Lemma A.2''.} $U$ satisfies both hypotheses. $U'$ is piecewise
Lipschitz, because each $U_k$ is twice continuously differentiable on $[0,1]$, but it
need not be continuous. At a junction $x=k/N$, the left and right derivatives of $U$
are slopes along two different IECITs, and nothing forces them to agree. Without
continuity of $U'$, the lemma does not apply, $U'$ need not be absolutely continuous,
and step~(iii) does not follow: a downward jump of $U'$ at a junction is not captured
by $\int U''$.
 
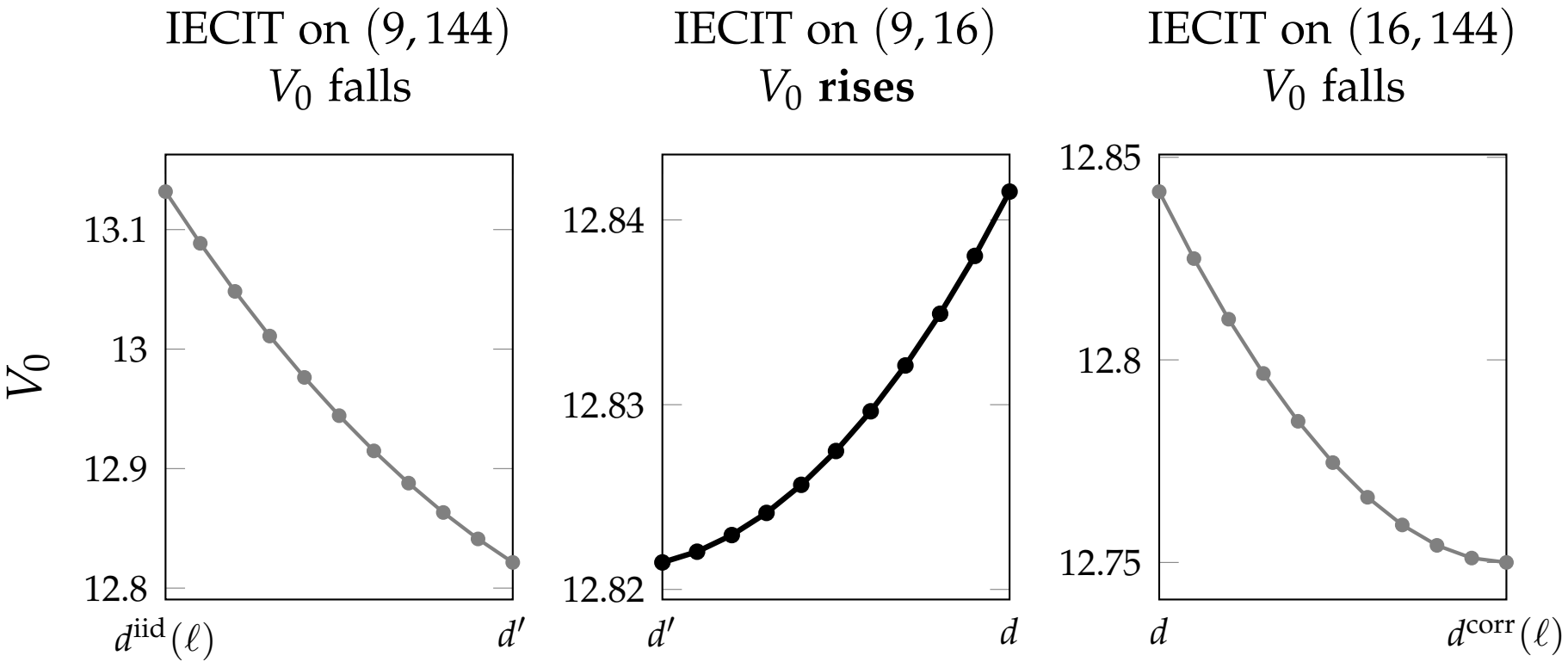
\begin{figure}[!ht]
    \centering
    \begin{tikzpicture}
    \begin{groupplot}[
        group style={group size=3 by 1, horizontal sep=1.15cm},
        width=4.25cm, height=5.0cm,
        xmin=0, xmax=1, xtick={0,1},
        scaled y ticks=false,
        yticklabel style={/pgf/number format/fixed,/pgf/number format/precision=2},
        tick label style={font=\scriptsize},
        title style={font=\small, align=center},
        every axis plot/.append style={mark=*, mark size=1.2pt},
    ]
    \nextgroupplot[title={IECIT on $(9,144)$\\ $V_0$ falls},
        xticklabels={$d^{\mathrm{iid}}(\ell)$,$d'$}, ylabel={$V_0$}]
    \addplot[gray, thick] coordinates {
        (0.0,13.13179) (0.1,13.08852) (0.2,13.04829) (0.3,13.01092) (0.4,12.97630)
        (0.5,12.94429) (0.6,12.91482) (0.7,12.88782) (0.8,12.86326) (0.9,12.84113)
        (1.0,12.82146)};
    \nextgroupplot[title={IECIT on $(9,16)$\\ $V_0$ \textbf{rises}},
        xticklabels={$d'$,$d$}]
    \addplot[black, very thick] coordinates {
        (0.0,12.82146) (0.1,12.82204) (0.2,12.82294) (0.3,12.82414) (0.4,12.82566)
        (0.5,12.82749) (0.6,12.82964) (0.7,12.83212) (0.8,12.83492) (0.9,12.83805)
        (1.0,12.84153)};
    \nextgroupplot[title={IECIT on $(16,144)$\\ $V_0$ falls},
        xticklabels={$d$,$d^{\mathrm{corr}}(\ell)$}]
    \addplot[gray, thick] coordinates {
        (0.0,12.84153) (0.1,12.82500) (0.2,12.81004) (0.3,12.79665) (0.4,12.78484)
        (0.5,12.77464) (0.6,12.76608) (0.7,12.75925) (0.8,12.75421) (0.9,12.75108)
        (1.0,12.75000)};
    \end{groupplot}
    \end{tikzpicture}
    \caption{Utility $V_0$ along the chain
    $d^{\mathrm{iid}}(\ell)\to d'\to d\to d^{\mathrm{corr}}(\ell)$, each IECIT evaluated
    at eleven points. Each panel has its own vertical scale. The proof glues the
    corresponding pieces of $\tilde V_0$, a strictly increasing transformation of $V_0$, into one function $U$ and infers from the slope at the right end that $U$
    is nonincreasing. The middle panel shows that it is not.}
    \label{fig:zigzag}
\end{figure}

Our counterexample shows exactly this. A third IECIT, on $(c,c')=(16,144)$ with
$\varepsilon=1/9$, takes $d$ to $d^{\mathrm{corr}}(\ell)$, where
$V_0\bigl(d^{\mathrm{corr}}(\ell)\bigr)=51/4=12.75$. The chain
$d^{\mathrm{iid}}(\ell)\to d'\to d\to d^{\mathrm{corr}}(\ell)$ has $N=3$, with
$U(\tfrac13)=\tilde V_0(d')$ and $U(\tfrac23)=\tilde V_0(d)$. Each $U_k$ is convex, and
$U'(1)=0$, so step~(i) holds. But at $x=2/3$, the lottery $d$, the derivative of $U$
jumps from
\[
    U'\bigl(\tfrac23^-\bigr)=\frac{200}{42849}>0
    \qquad\text{to}\qquad
    U'\bigl(\tfrac23^+\bigr)=-\frac{1984}{89401}<0 .
\]
So $U'$ is not continuous, the lemma cannot be applied to $U'$, and the conclusion of step~(iii) does not hold here. Indeed,
$U'\bigl(\tfrac13^+\bigr)=101/180625>0$. Since $U_2$ is convex, $U'>0$ on all of
$\bigl(\tfrac13,\tfrac23\bigr)$, so $U$ rises along the second IECIT. This is
$d\succ_0 d'$. Figure~\ref{fig:zigzag} shows the resulting zigzag.\footnote{R code
that reproduces the values of $V_0$, the derivatives of $U$ and the coordinates of
Figure~\ref{fig:zigzag} is available from the authors upon request.}
 
\subsection{Proposition~3}\label{sec:proof-prop3}

The proof of Proposition~3 \parencite[Appendix~A.9]{stanca2026} first reduces the claim to two steps: if $d'$ differs from $d^{\mathrm{iid}}(\ell)$ by an IECIT and $d$ differs from $d'$ by an IECIT, then $d\ge_B d'\ge_B d^{\mathrm{iid}}(\ell)$. It then writes both IECITs on the same pair $(c,c')$. The matrices $M[d']$ and $M[d]$ then differ only in the rows and columns indexed by $c$ and $c'$, and the proof constructs a garbling matrix $G$ that mixes these two rows and leaves all other rows unchanged.

The case in which the two IECITs act on different pairs is not covered, and there a garbling need not exist. In our example, the first IECIT acts on $(9,144)$ and the second on $(9,16)$, and Section~\ref{sec:ce-prop3} shows that no stochastic matrix $G$ satisfies $M[d']=G\,M[d]$.

\section{Correction}\label{sec:correction}
The counterexample applies IECITs to a different pair of
consumption levels at each step. We now revise the definition
of an IECIT so that each transformation acts on all pairs
simultaneously, with the size of each transfer proportional
to the product of the corresponding marginal probabilities.
With this revision, Proposition~3 and Theorem~1 hold, the
latter under an assumption weaker than UPI.

\subsection{A revised IECIT}\label{sec:revised-iecit}

\begin{definition}[Revised IECIT]
Consider $d=(c_0,m),d'=(c_0,m')\in D_{0,s}^*$. Say that $d$
differs from $d'$ by an \emph{intertemporal elementary correlation
increasing transformation} (IECIT) if and only if $m_1=m_1'$ and
there exists $\varepsilon\geq 0$ such that \textbf{for all}
$c,c'\in\operatorname{supp}m_1$ with $c\neq c'$,
\begin{align*}
    m_2(c\mid c)   &= m_2'(c\mid c)+\varepsilon(1-m_1'(c)),\\
    m_2(c'\mid c)  &= m_2'(c'\mid c)-\varepsilon m_1'(c'),\\
    m_2(c'\mid c') &= m_2'(c'\mid c')+\varepsilon(1-m_1'(c')),\\
    m_2(c\mid c')  &= m_2'(c\mid c')-\varepsilon m_1'(c),
\end{align*}
and $m_2(z\mid c)=m_2'(z\mid c)$ otherwise.
\end{definition}
Write $d\ge_C^*d'$ if $d$ can be obtained from $d'$ by finitely many
revised IECITs. Starting from an i.i.d.\ lottery, these lotteries admit a simple characterization. For $\ell\in\Delta_s(C)$ and $\lambda\in[0,1]$, define
$d_\lambda(\ell)=(c_0,m_\lambda)$, where $c_0$ is the initial consumption of $d^{\mathrm{iid}}(\ell)$, by $m_{1,\lambda}=\ell$ and,
for every $c\in\operatorname{supp}\ell$ and $z\in C$,
\begin{equation}\label{eq:common-persistence}
    m_{2,\lambda}(z\mid c)
    :=(1-\lambda)\ell(z)+\lambda\mathbf{1}_{\{z=c\}}.
\end{equation}
Then $d\ge_C^*d^{\mathrm{iid}}(\ell)$ if and only if
$d=d_\lambda(\ell)$ for some $\lambda\in[0,1]$. Indeed, $d_0(\ell)=d^{\mathrm{iid}}(\ell)$, and a revised IECIT with parameter $\varepsilon$ adds $\varepsilon\bigl(\mathbf{1}_{\{z=c\}}-\ell(z)\bigr)$ to each $m_{2,\lambda}(z\mid c)$, which turns $d_\lambda(\ell)$ into $d_{\lambda+\varepsilon}(\ell)$; all probabilities remain nonnegative if and only if $\lambda+\varepsilon\leq1$.\footnote{Here we assume that
$\ell$ is nondegenerate. If $\ell$ is degenerate, every
revised IECIT leaves the lottery unchanged and all the
$d_\lambda(\ell)$ coincide.} Thus, the lotteries that are at least as correlated as a given i.i.d.\ lottery under the revised order are parametrized by a single correlation parameter $\lambda$: with probability $\lambda$, period-1 consumption is repeated in period~2, and otherwise period-2 consumption is drawn independently from $\ell$.

The original IECIT acts on one pair of consumption levels at a time, whereas the revised IECIT acts on all pairs in the support of $m_1$ with a single parameter $\varepsilon$. For each pair $\{c,c'\}$, it moves mass
$\varepsilon m_1(c)m_1(c')$ from $(c,c')$ to $(c,c)$ and an equal
mass from $(c',c)$ to $(c',c')$. These moves can be carried out one pair at a time by original IECITs, so $d\ge_C^*d'$ implies
$d\ge_Cd'$. With two consumption levels there is only one pair, and the two orders coincide. With three or more levels, $d\ge_Cd'$ need not imply $d\ge_C^*d'$: the revised order is more restrictive and admits fewer patterns of correlation.
 
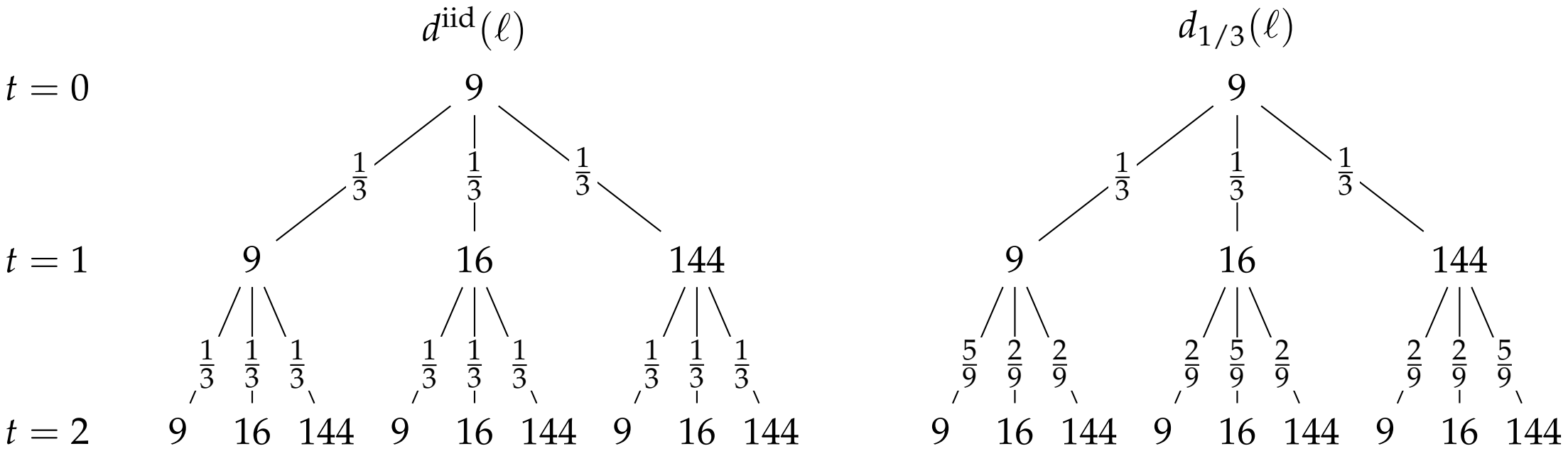
\begin{figure}[!ht]
    \centering
    \begin{tikzpicture}[
        x=.69cm,y=1cm,font=\small
    ]
        \node[anchor=east] at (-5,0) {$t=0$};
        \node[anchor=east] at (-5,-1.6) {$t=1$};
        \node[anchor=east] at (-5,-3.2) {$t=2$};

        \lotterytree{0cm}{d^{\mathrm{iid}}(\ell)}{
            9/-4/9/\tfrac13,9/-3/16/\tfrac13,9/-2/144/\tfrac13,
            16/-1/9/\tfrac13,16/0/16/\tfrac13,16/1/144/\tfrac13,
            144/2/9/\tfrac13,144/3/16/\tfrac13,144/4/144/\tfrac13}

        \lotterytree{7.1cm}{d_{1/3}(\ell)}{
            9/-4/9/\tfrac59,9/-3/16/\tfrac29,9/-2/144/\tfrac29,
            16/-1/9/\tfrac29,16/0/16/\tfrac59,16/1/144/\tfrac29,
            144/2/9/\tfrac29,144/3/16/\tfrac29,144/4/144/\tfrac59}
    \end{tikzpicture}
    \caption{The independent lottery before and after a revised IECIT
    of size $\varepsilon=1/3$.}
    \label{fig:revised-iecit}
\end{figure}

To see this, Figure~\ref{fig:revised-iecit} represents the same independent lottery as
the counterexample, with $c_0=9$ and $\ell$ uniform on $\{9,16,144\}$.
The lottery $d_{1/3}(\ell)$ on the right is obtained by applying a
revised IECIT with $\varepsilon=1/3$. After each outcome at $t=1$,
the probability of consuming that same level at $t=2$ goes up from
$1/3$ to $5/9$. The other two probabilities go down from $1/3$ to $2/9$.
Thus, all the conditional probabilities change after a single revised IECIT. In contrast, in the previous counterexample the first IECIT acts on $\{9,144\}$, so the probability of consuming
$16$ after $9$ stays at $1/3$ in $d'$. Hence $d'\not\ge_C^*d^{\mathrm{iid}}(\ell)$. Moreover, $d\not\ge_C^*d'$, because every revised IECIT with $\varepsilon>0$ raises $m_2(144\mid144)$, which equals $2/3$ in both $d'$ and $d$.

\subsection{Revised Proposition~3}\label{sec:corr-prop3}

We now verify that Proposition~3 holds with the revised correlation order $\ge_C^*$. This restores the informational ordering underlying the trade-off between information and hedging described in Section~\ref{sec:setup}.

\begin{proposition}[Proposition~3, revised]
Consider $\ell\in\Delta_s(C)$ and $d,d'\in D_{0,s}^*$.
Then, it holds that
\[
    d\ge_C^* d'\ge_C^* d^{\mathrm{iid}}(\ell)
    \quad\Longrightarrow\quad
    d\ge_B d'\ge_B d^{\mathrm{iid}}(\ell).
\]
\end{proposition}

\noindent\emph{Proof.} See Appendix~\ref{app:proof-prop3}.

\subsection{Revised Theorem~1}\label{sec:corr-theorem1}

We adapt Definition~7 to the revised correlation order: preferences $\succeq$ exhibit \emph{correlation aversion} if
for every $d,d'\in D^*_{0,s}$ and $\ell\in\Delta_s(C)$,
\[
    d\ge_C^* d'\ge_C^* d^{\mathrm{iid}}(\ell)
    \quad\Longrightarrow\quad
    d^{\mathrm{iid}}(\ell)\succeq_0 d'\succeq_0 d.
\]
In the remainder of this section, correlation aversion refers to this definition.

We can also weaken the assumption of UPI in the original Theorem~1. As we show in Appendix~\ref{sec:upi}, UPI is equivalent to DARA and IRRA. Since IRRA already appears in the condition of the theorem below, it suffices to assume DARA instead of UPI.

\begin{theorem}[Theorem~1, revised]
Consider $\varphi\in C^3$ that satisfies DARA. Then every preference
relation $\succeq$ with KP representation $(\varphi,u,\beta)$
exhibits correlation aversion if and only if $\varphi$ is concave
and satisfies IRRA.
\end{theorem}

\noindent\emph{Proof.} See Appendix~\ref{app:proof-theorem1}.

Thus, replacing UPI with DARA enlarges the class of risk
adjustments covered by the characterization, while leaving
unchanged the class for which it yields correlation aversion.

To illustrate the revised Theorem~1, consider again the Epstein--Zin preferences from Section~\ref{sec:counterexample}, with $(\alpha,\rho,\beta)=(-\tfrac12,\tfrac12,\tfrac12)$. Their risk adjustment $\varphi(x)=-4/x$ satisfies DARA and IRRA, since $A_\varphi(x)=2/x$ and $R_\varphi(x)=2$. By the revised Theorem~1,
$V_0(d_\lambda(\ell))$ is therefore nonincreasing in $\lambda$.
For the two lotteries in Figure~\ref{fig:revised-iecit},
recursion~\eqref{eq:recursion} gives
\[
    \begin{aligned}
        V_0\bigl(d^{\mathrm{iid}}(\ell)\bigr)&=\frac{55101}{4196}\approx13.132,\\
        V_0\bigl(d_{1/3}(\ell)\bigr)&=\frac{1397301}{108028}\approx12.935.
    \end{aligned}
\]
Thus $d^{\mathrm{iid}}(\ell)\succ_0 d_{1/3}(\ell)$.

\subsection{Implications for other results}\label{sec:other}
Where the original article invokes Theorem~1 to conclude that preferences exhibit correlation aversion, the conclusion holds for the revised notion, because UPI implies DARA, so that the revised Theorem~1 applies. Corollary~1 uses Theorem~1 only for lotteries with two consumption levels, for which the two orders coincide. Proposition~A.2 remains valid under the original definition of
correlation aversion. Under the revised definition, it holds
with $\ge_C^*$ in place of $\ge_C$ throughout. In both cases,
the conclusion follows by continuity of $V_0$. Proposition~S.2 in the Supplemental Appendix holds with $\ge_C^*$ in place of $\ge_C$, because its proof applies Theorem~1 to $\varphi$ and $\mathrm{CAA}(\varphi)$, both of which satisfy UPI and hence DARA. 

Corollary~1, Corollary~A.2, and Theorem~2  assume IRRA in addition to UPI, the latter through SCA. Since UPI is equivalent to DARA and IRRA (Appendix~\ref{sec:upi}), these results can equivalently be stated with DARA in place of UPI. Corollary~A.1 uses UPI only through Proposition~1 at the given discount factor $\beta$, so PERU at that $\beta$ suffices in place of UPI. Theorem~S.3 and Proposition~S.1  require an additional correction, which we describe next.

In Definitions~S.1 and~S.2 of the Supplemental Appendix, replace
$\ge_C$ with $\ge_C^*$. Fix $\rho\in(0,1)$ and set
$\psi(x):=\varphi(x^{1/\rho})$. In the first part of Theorem~S.3
and in Proposition~S.1, replace UPI on $\varphi$ with DARA on $\psi$.

For the first part of Theorem~S.3, let $\varphi\in C^3$ be concave
and suppose that $\psi$ satisfies DARA. Then $\varphi$ satisfies
IRRA if and only if, for every admissible $\beta$ and every solution
$V$ of equation~(1) of the Supplemental Appendix, the preferences
represented by $(\varphi,\rho,\beta,V)$ exhibit correlation aversion.
The second part retains the original assumptions that
$\varphi\in C^4$ satisfies UPI and SCA. Proposition~S.1 assumes
that $\varphi\in C^3$ satisfies IRRA and that $\psi$ satisfies DARA.

To see why these changes are needed, set $W=V^\rho$. Then equation~(1) of the Supplemental Appendix becomes
\[
    W(c,m)=c^\rho+\beta\psi^{-1}\bigl(\mathbb E_m\psi(W)\bigr).
\]
Since $R_\psi(x)=[R_\varphi(x^{1/\rho})+\rho-1]/\rho$,
$\psi$ satisfies IRRA if and only if $\varphi$ does. Under DARA
on $\psi$, IRRA also implies that $\psi$ is concave
(Appendix~\ref{sec:upi}). UPI on $\varphi$ alone does not imply
DARA on $\psi$. For instance, if $\varphi(x)=x$ and $\rho=1/2$,
then $\varphi$ satisfies UPI, whereas $\psi(x)=x^2$ has
$A_\psi(x)=-1/x$, which is strictly increasing. Since $\mathrm{PE}_{\succeq}(d)=V(d)$, we have
$W(d)=u(\mathrm{PE}_{\succeq}(d))$, where $u(c)=c^\rho$.
Hence, sufficiency in the first part of Theorem~S.3 follows
from the revised Theorem~1 applied to the induced lotteries
in Definition~S.1 with risk adjustment $\psi$ and utility
$u$. Necessity follows from the same binary lotteries as
in the proof of Theorem~1, with zero consumption after
period~2, which is admissible since Section~S.1 of the
Supplemental Appendix assumes $C=[0,\infty)$.

The second part of Theorem~S.3 follows directly from the
corrected proof of Theorem~2 (Appendix~\ref{sec:corr-theorem2}),
applied to the certainty equivalent generated by $\varphi$. The proof of Proposition~S.1 goes through upon replacing
$\varphi$ with $\psi$ in all certainty equivalents and omitting
the appeals to Theorem~S.3 and Proposition~2, since $\psi$
already satisfies DARA and IRRA.

\section*{Use of Generative AI}
Claude (Anthropic) and ChatGPT (OpenAI) were used at all stages of this research, including streamlining and checking arguments, assisting with computations in the examples, and preparing the manuscript. We verified all results and take full responsibility for the content of this paper.


\newpage

\appendix

\section*{Appendix A: Proofs}
\refstepcounter{section}

\subsection{Revised Proposition 3}\label{app:proof-prop3}

\begin{proof}
Suppose that $d\ge_C^* d'\ge_C^* d^{\mathrm{iid}}(\ell)$. By Section~\ref{sec:revised-iecit}, there exist $\lambda,\lambda'\in[0,1]$,
with $\lambda\geq\lambda'$, such that $d=d_\lambda(\ell)$ and
$d'=d_{\lambda'}(\ell)$. Since $d_0(\ell)=d^{\mathrm{iid}}(\ell)$,
it suffices to show that $d_\lambda(\ell)\ge_B d_{\lambda'}(\ell)$
for every $0\leq\lambda'<\lambda\leq1$. For $\lambda'=\lambda$, take $G$ to be the identity matrix.

Let $d_\lambda(\ell)=(c_0,m)$ and $d_{\lambda'}(\ell)=(c_0,m')$.
Moreover, let $\operatorname{supp}\ell=\{z_1,\ldots,z_n\}$, and
denote by $p$ the probability row vector
\[
    p=\begin{bmatrix}
        \ell(z_1)&\cdots&\ell(z_n)
    \end{bmatrix}.
\]
Denote by $\mathbf{1}$ the $n\times 1$ vector of ones and by $I$
the $n\times n$ identity matrix.  Index the rows and columns of
$M[d_\lambda(\ell)]$ by $z_1,\ldots,z_n$.

First, assume that $\lambda'>0$. By
\eqref{eq:common-persistence}, for every pair $(i,j)$ we have
\[
    m_2(z_j\mid z_i)
    =(1-\lambda)\ell(z_j)+\lambda\mathbf{1}_{\{i=j\}}
    =(1-\lambda)(\mathbf{1}p)_{ij}+\lambda I_{ij}.
\]
Since $\lambda>0$, these rows are distinct, and the row indexed by $z_i$ occurs with probability $\ell(z_i)$. Thus
\[
    M[d_\lambda(\ell)]
    =(1-\lambda)\mathbf{1}p+\lambda I,
    \qquad
    \mu[d_\lambda(\ell)]=p.
\]
The same holds for $M[d_{\lambda'}(\ell)]$ and $\mu[d_{\lambda'}(\ell)]$.
Let
\[
    G=\left(1-\frac{\lambda'}{\lambda}\right)\mathbf{1}p
      +\frac{\lambda'}{\lambda}I.
\]
Since $0<\lambda'/\lambda<1$, $G$ is a convex combination of two
stochastic matrices. Using $p\mathbf{1}=1$ and hence
$(\mathbf{1}p)^2=\mathbf{1}p$, we obtain
\begin{align*}
    G M[d_\lambda(\ell)]
    &=\left[\left(1-\frac{\lambda'}{\lambda}\right)\mathbf{1}p
      +\frac{\lambda'}{\lambda}I\right]
      \left[(1-\lambda)\mathbf{1}p+\lambda I\right]\\
    &=(1-\lambda')\mathbf{1}p+\lambda'I\\
    &=M[d_{\lambda'}(\ell)].
\end{align*}
Also, $pG=p$, so
\[
    \mu[d_{\lambda'}(\ell)]G
    =pG=p
    =\mu[d_\lambda(\ell)].
\]

Now assume that $\lambda'=0$. The conditional distribution is $\ell$
after every first-period outcome, so $M[d_{\lambda'}(\ell)]$ has the single row $p$. Hence
\[
    M[d_{\lambda'}(\ell)]=p,
    \qquad
    \mu[d_{\lambda'}(\ell)]=[1].
\]
With $G=p$, we have
\[
    G M[d_\lambda(\ell)]
    =p\left[(1-\lambda)\mathbf{1}p+\lambda I\right]
    =p=M[d_{\lambda'}(\ell)]
\]
and
\[
    \mu[d_{\lambda'}(\ell)]G
    =[1]p=p=\mu[d_\lambda(\ell)].
\]

In both cases, $G$ is a stochastic matrix with the required properties. Since both lotteries have $m_1=\ell$, we have
$d_\lambda(\ell)\ge_B d_{\lambda'}(\ell)$, as desired.
\end{proof}

\subsection{Revised Theorem 1}\label{app:proof-theorem1}

\begin{proof}
Necessity follows by the same reasoning as in the proof of the original Theorem~1, which uses only lotteries with two consumption levels, for which the revised and original correlation orders coincide. We now prove sufficiency. Suppose that $\varphi$ is concave and
satisfies IRRA. Fix a preference relation $\succeq$ with KP
representation $(\varphi,u,\beta)$ and suppose that
$d\ge_C^*d'\ge_C^*d^{\mathrm{iid}}(\ell)$. By Section~\ref{sec:revised-iecit}, we can write $d=d_\lambda(\ell)$ and
$d'=d_{\lambda'}(\ell)$ for some $0\leq\lambda'\leq\lambda\leq1$.
It therefore suffices to show that
\[
    g(\lambda):=\tilde V_0\bigl(d_\lambda(\ell)\bigr)
\]
is nonincreasing on $[0,1]$.

Let $\operatorname{supp}\ell=\{z_1,\ldots,z_n\}$,
$p_i=\ell(z_i)$, $x_i=u(z_i)$, and
$\bar\varphi=\sum_{i=1}^n p_i\varphi(x_i)$.
First assume that $x_i>0$ for every $i$. By
\eqref{eq:common-persistence}, the conditional expectation of
$\varphi(V_2)$ given consumption $z_i$ at $t=1$ is
$$
    t_i(\lambda):=\sum_{j=1}^n m_{2,\lambda}(z_j\mid z_i)\varphi(x_j)
    =(1-\lambda)\bar\varphi+\lambda\varphi(x_i).$$
Hence, by \eqref{eq:recursion},
\[
    g(\lambda)=\sum_{i=1}^n p_i
    \varphi\bigl(x_i+\beta\varphi^{-1}(t_i(\lambda))\bigr).
\]

By Appendix~\ref{sec:upi}, DARA and IRRA imply \eqref{eq:PERU}. By \textcite[Lemma~A.1]{stanca2026}, it follows that
\[
t\mapsto\varphi\bigl(x_i+\beta\varphi^{-1}(t)\bigr)
\] 
is convex for every $i$. Since each $t_i(\lambda)$ is affine in $\lambda$, $g$ is convex on $[0,1]$.

It remains to show that $g'(1)\leq0$. Differentiating, we obtain
\[
    g'(\lambda)=\beta\sum_{i=1}^n p_i
    \bigl(\varphi(x_i)-\bar\varphi\bigr)
    \frac{\varphi'\bigl(x_i+\beta\varphi^{-1}(t_i(\lambda))\bigr)}
    {\varphi'\bigl(\varphi^{-1}(t_i(\lambda))\bigr)}.
\]
Since $t_i(1)=\varphi(x_i)$, letting
\[
    k(x)=\frac{\varphi'((1+\beta)x)}{\varphi'(x)},
\]
we have
\begin{align*}
    g'(1)
    &=\beta\sum_{i=1}^n p_i
    \bigl(\varphi(x_i)-\bar\varphi\bigr)k(x_i)\\
    &=\beta\sum_{i=1}^n\sum_{j=1}^n p_ip_j
    \bigl(\varphi(x_i)-\varphi(x_j)\bigr)k(x_i)\\
    &=\frac{\beta}{2}\sum_{i=1}^n\sum_{j=1}^n p_ip_j
    \bigl(\varphi(x_i)-\varphi(x_j)\bigr)
    \bigl(k(x_i)-k(x_j)\bigr).
\end{align*}
Since
\[
    (\log k)'(x)
    =-\frac{R_\varphi((1+\beta)x)-R_\varphi(x)}{x}
    \leq 0
\]
by IRRA, $k$ is nonincreasing. Because $\varphi$ is increasing, each summand
in the last expression is nonpositive. Hence $g'(1)\leq0$.

By convexity of $g$, $g'(\lambda)\leq g'(1)\leq0$ for every
$\lambda\in(0,1)$. Consequently,
\[
    g(0)\geq g(\lambda')\geq g(\lambda),
\]
so that $d^{\mathrm{iid}}(\ell)\succeq_0 d'\succeq_0 d$, as desired.
If $0\in u(C)$ and some $x_i=0$, the same conclusion follows by
replacing $x_i$ with $\delta>0$ and letting $\delta\downarrow0$,
by continuity of $\varphi$ and $\varphi^{-1}$.
\end{proof}

\subsection{A remark on UPI}\label{sec:upi}
The assumption of UPI in Theorem~1 is stronger than needed, because UPI already implies IRRA. To see this, let $y\downarrow0$ in \eqref{eq:PERU}. By continuity of $\varphi''/\varphi'$ at
$\beta x>0$, we obtain
\begin{equation*}
    -\beta\,\frac{\varphi''(\beta x)}{\varphi'(\beta x)}
    \leq -\frac{\varphi''(x)}{\varphi'(x)}
    \qquad
    \text{for every }x\in\operatorname{int}u(C)
    \text{ and }\beta\in(0,1].
\end{equation*}
Multiplying both sides by $x$ gives
\begin{equation*}
    R_\varphi(\beta x)\leq R_\varphi(x)
    \qquad
    \text{for every }x\in\operatorname{int}u(C)
    \text{ and }\beta\in(0,1].
\end{equation*}
For every $0<y\leq x$, setting $\beta=y/x$ gives
$R_\varphi(y)\leq R_\varphi(x)$, so $\varphi$ satisfies IRRA.

For the revised Theorem~1, it suffices to assume that the KP
preferences with representation $(\varphi,u,1)$ exhibit PERU. By \eqref{eq:PERU} with $\beta=1$, this is equivalent to assuming that $\varphi$ satisfies DARA. This assumption is strictly weaker than UPI, which requires PERU for every $\beta\in(0,1]$, and it is independent of IRRA. Conversely, DARA and IRRA together imply UPI: for all $x,y>0$ and $\beta\in(0,1]$,
\[
    \beta A_\varphi(\beta x+y)
    \leq\beta A_\varphi(\beta x)
    =\frac{R_\varphi(\beta x)}{x}
    \leq\frac{R_\varphi(x)}{x}
    =A_\varphi(x),
\]
where the first inequality follows from DARA and the second from IRRA. Since UPI implies DARA by Proposition~2 and IRRA by the argument above, UPI is equivalent to DARA and IRRA.

Note that under DARA, IRRA already implies concavity: for $0<y<x$, $yA_\varphi(y)=R_\varphi(y)\leq R_\varphi(x)=xA_\varphi(x)\leq xA_\varphi(y)$, so $A_\varphi(y)\geq0$. The condition ``concave and IRRA'' in the revised Theorem~1 therefore reduces to IRRA; we state concavity to keep the parallel with the original result.

\section*{Appendix B: Additional Corrections}
\refstepcounter{section}
\setcounter{table}{0}
\renewcommand{\thetable}{B.\arabic{table}}

In this appendix, references to Appendix~A.7 and A.9, to results and equations numbered A.\,$x$, and to the Supplemental Appendix are to the original article.

\subsection{Numerical corrections to Appendix~A.7}\label{sec:corr-hara}

On p.~2285, the HARA parameters $(\gamma,b)=(-2,0.72)$ yield
$\Delta_{\mathrm{POS}}^{\%}\approx0.0158$, rather than the reported
value of $0.0341$. To match the EZ benchmark $(\gamma,b)=(-27,0)$
in terms of the measure of correlation aversion defined in
equation~(9) of the paper, we keep $b=0.72$ and $\beta=0.998$ and set $\gamma\approx-6.3182$.
Both specifications then yield
$\Delta_{\mathrm{POS}}^{\%}\approx0.0341$.

Table~\ref{tab:corr-hara} reports the corrected averages of
$ER_\varphi(x,x)$ and $R_\varphi(x)$ on p.~2286 over
$[u(5),u(10)]$.\footnote{R code that reproduces the calibration
of $\gamma$, the values of $\Delta_{\mathrm{POS}}^{\%}$ and
the entries in Table~\ref{tab:corr-hara} is available from
the authors upon request.}

\begin{table}[!ht]
    \centering
    \caption{Average preference for early resolution and relative
    risk aversion under HARA and EZ preferences.}
    \label{tab:corr-hara}
    \begin{tabular}{@{}l@{\qquad\qquad}cc@{}}
        \toprule
        & HARA & EZ \\
        & $(\gamma,b)=(-6.3182,0.72)$ & $(\gamma,b)=(-27,0)$ \\
        \midrule
        \addlinespace[6pt]
        $\displaystyle\frac{1}{u(10)-u(5)}
        \int_{u(5)}^{u(10)} ER_\varphi(x,x)\,dx$
        & $0.2278$ & $2.4284$ \\
        \addlinespace[10pt]
        $\displaystyle\frac{1}{u(10)-u(5)}
        \int_{u(5)}^{u(10)} R_\varphi(x)\,dx$
        & $3.8293$ & $28$ \\
        \addlinespace[6pt]
        \bottomrule
    \end{tabular}
\end{table}

The main conclusion of Appendix~A.7 remains unchanged: At the same
level of correlation aversion (i.e., for the same value of $\Delta_{\mathrm{POS}}^{\%}$), HARA preferences exhibit lower average relative risk aversion and a weaker preference for early resolution of uncertainty than EZ preferences.

\subsection{Duality formulas in the proof of Theorem~2 in Appendix~A.9}
\label{sec:corr-theorem2}

For every $m_t\in\Delta_s(D_{t+1})$, the cost function in the
display immediately preceding (A.6) should be
\[
    I^t_{\varphi,u,\beta}(\ell\Vert m_t):=
    \begin{cases}
        M_{\hat\varphi,m_t}(V_{t+1})-
        \displaystyle\inf_{\substack{\xi\in L^\infty_+(m_t)\\
        M_{\hat\varphi,m_t}(\xi)\geq M_{\hat\varphi,m_t}(V_{t+1})}}
        \mathbb E_\ell\xi
        & \text{if }\ell\ll m_t,\\[6pt]
        +\infty & \text{otherwise}.
    \end{cases}
\]
For $m_t$ with infinite support, one may set
$I^t_{\varphi,u,\beta}(m_t\Vert m_t)=0$ and
$I^t_{\varphi,u,\beta}(\ell\Vert m_t)=+\infty$ for $\ell\neq m_t$. Recall that both Theorem~2 and (A.6) claim the variational
representation only for $(c,m_t)\in D_{t,s}$, in which case
$m_t$ has finite support. The extension to reference measures
with infinite support serves only to define a statistical
distance on the entire domain
$\Delta_b(D_{t+1})\times\Delta_b(D_{t+1})$
and has no bearing on the representation. Moreover, the sentence immediately preceding Theorem~S.3 in the
Supplemental Appendix should read: ``By stationarity,
the cost function can be chosen to be independent of time,
although it need not be uniquely determined by the
representation.''

For Epstein--Zin preferences with $0<\rho<1$ and $\alpha<0$, the
corrected cost retains the connection with R\'enyi divergence.
Indeed, for $q=\alpha/(\alpha-\rho)$, $m_t\in\Delta_s(D_{t+1})$
and $\ell\ll m_t$, the cost formula preceding (A.7) and
equation~(A.7) on p.~2298 become
\[
\begin{aligned}
    I^t_{\varphi,u,\beta}(\ell\Vert m_t)
    &=\left(\mathbb E_{m_t}V_{t+1}^{\alpha/\rho}\right)^{\rho/\alpha}
    \left\{1-\left(\mathbb E_{m_t}\!\left[
    \left(\frac{d\ell}{dm_t}\right)^q\right]\right)^{1/q}\right\}\\[6pt]
    &=\left(\mathbb E_{m_t}V_{t+1}^{\alpha/\rho}\right)^{\rho/\alpha}
    \left[1-\exp\!\left(-\frac{1-q}{q}R_q(\ell\Vert m_t)\right)\right].
\end{aligned}
\]
Equation~(A.6) in the paper remains unchanged. The last sentence of the proof of Theorem~2 and the reference to the necessity of SCA following the theorem
should be deleted. The statement of Theorem~2  can remain unchanged, although as discussed previously, under SCA, UPI can equivalently be
replaced by DARA. 

These corrections rest on the following observations. First, the codomain of $M_{\varphi,p}^*$ should be $\mathbb R\cup\{-\infty\}$. The last part of Lemma~A.4 should
conclude that
\[
    M_{\varphi,p}^*(q)>-\infty
    \quad\Longrightarrow\quad
    q\in\mathrm{ca}(\Sigma,p),\qquad q\geq0,\qquad q(S)\geq1.
\]
Indeed, since $p$ has finite support, every
$q\in\mathrm{ba}(\Sigma,p)$ is countably additive.
Monotonicity rules out negative weights, while constant
payoffs $x\mathbf 1$ yield $(q(S)-1)x$ in the conjugate, ruling
out $q(S)<1$ as $x\to\infty$.

In Lemma~A.5, add UPI to the assumption of SCA so that
Corollary~A.2 applies. For finitely supported $m_t$, extend the
certainty equivalent by continuity to the nonnegative orthant
and by $-\infty$ elsewhere. By the corrected Lemma~A.4, each
measure with finite conjugate can be written as $k\ell$, where
$k\geq1$ and $\ell$ is a probability measure. The correct
Fenchel--Moreau formula is therefore
\[
    M_{\hat\varphi,m_t}(\xi)
    =\inf_{\substack{\ell\in\Delta_b(D_{t+1}),\ \ell\ll m_t\\ k\geq1}}
    \left\{k\mathbb E_\ell\xi-M_{\hat\varphi,m_t}^*(k\ell)\right\},
    \qquad \xi\in L^\infty(m_t).
\]

To recover (A.6), observe that $V_{t+1}$ is feasible in the
definition of the corrected cost and that every feasible $\xi$
satisfies $k\mathbb E_\ell\xi\geq M_{\hat\varphi,m_t}(V_{t+1})
+M_{\hat\varphi,m_t}^*(k\ell)$ for every $k\geq1$ and $\ell\ll m_t$.
Hence,
\[
    0\leq \mathbb E_\ell V_{t+1}
    +I^t_{\varphi,u,\beta}(\ell\Vert m_t)
    -M_{\hat\varphi,m_t}(V_{t+1})
    \leq
    \frac{k\mathbb E_\ell V_{t+1}
    -M_{\hat\varphi,m_t}^*(k\ell)-M_{\hat\varphi,m_t}(V_{t+1})}{k}.
\]
By Fenchel--Moreau, the numerator has infimum zero over $(k,\ell)$.
Since $k\geq1$, the middle expression has infimum zero over $\ell$.
On the closed simplex of probabilities $\ell\ll m_t$, the cost is
convex and lower semicontinuous as a supremum of continuous affine
functions. Feasibility of the constant payoff
$M_{\hat\varphi,m_t}(V_{t+1})$ and Jensen's inequality give
$I^t_{\varphi,u,\beta}(\ell\Vert m_t)\geq
I^t_{\varphi,u,\beta}(m_t\Vert m_t)=0$.
Thus the cost is a statistical distance, and compactness of
the simplex ensures attainment in (A.6).

Finally, for Epstein--Zin preferences, H\"older's inequality yields
\[
    \mathbb E_\ell\xi\geq
    M_{\hat\varphi,m_t}(\xi)
    \left(\mathbb E_{m_t}\!\left[
    \left(\frac{d\ell}{dm_t}\right)^q\right]\right)^{1/q}.
\]
The bound is sharp by taking $\xi$ proportional to
$(d\ell/dm_t+\varepsilon)^{q-1}$, with the same certainty
equivalent as $V_{t+1}$, and letting $\varepsilon\downarrow0$.
Substituting the resulting infimum into the corrected cost
function and using the definition of R\'enyi divergence gives (A.7).
\par

\printbibliography[title={References}]

\end{document}